\documentclass[a4paper]{article}

\usepackage[T1]{fontenc}
\usepackage{fix-cm}

\usepackage{url}
\usepackage[hidelinks]{hyperref}
\usepackage{authblk}
\usepackage{geometry}
\usepackage{amsmath,amssymb,amsthm}
\usepackage{array}
\usepackage[linesnumbered,ruled,vlined]{algorithm2e}
\DontPrintSemicolon

\SetCommentSty{mycommfont}
\SetArgSty{textnormal}
\SetKwInput{Notation}{Notation}
\SetKwInput{Predicates}{Predicates}
\SetKwProg{Fn}{function}{:}{end}
\SetKwInput{Variables}{Variables}
\SetKwInput{Parameter}{Parameter}
\SetKwInput{Note}{Note}
\SetKwInput{Remark}{Remark}
\SetKwInput{Initially}{Initially}

\usepackage{multirow}
\usepackage{xcolor}
\usepackage{xfrac}
\usepackage{booktabs,microtype}

\newtheorem{theorem}{Theorem}
\newtheorem{corollary}{Corollary}
\newtheorem{lemma}{Lemma}
\theoremstyle{definition}
\newtheorem{definition}{Definition}

\newcommand{\rank}{\mathtt{rank}}
\newcommand{\role}{\mathtt{role}}
\newcommand{\countRK}{\mathtt{countRK}}
\newcommand{\countRS}{\mathtt{countRS}}
\newcommand{\delayTimer}{\mathtt{delayTimer}}

\newcommand{\Z}{\mathbb{Z}_5}
\newcommand{\noverrho}{\frac{n}{\rho}}
\newcommand{\nsoverrho}{\frac{n^2}{\rho}}
\newcommand{\ex}{\mathbb{E}}

\newcommand{\ranking}{\textsc{Rank}}
\newcommand{\RoleName}[1]{\textup{\textsf{#1}}}
\newcommand{\roleResetting}{\RoleName{Resetting}}
\newcommand{\roleRanking}{\RoleName{Ranking}}
\newcommand{\roleVerifying}{\RoleName{Verifying}}

\newcommand{\propagatereset}{\textsc{PropagateReset}}
\newcommand{\giveRanks}{\textsc{GiveRanks}}
\newcommand{\dualbasedetector}{\textsc{DualBaseDetector}}

\newcommand{\calR}{\mathcal{R}}
\newcommand{\calL}{\mathcal{L}}

\title{Self-Stabilizing Ranking and Leader Election\\with Distributed Dual Bases}
\author[1]{Henry Austin}
\author[2]{Lukas Hintze}
\author[3]{Yuichi Sudo}
\author[4]{S{\'e}bastien Tixeuil}
\affil[1]{Durham University, Durham, United Kingdom}
\affil[2]{University of Hamburg, Hamburg, Germany}
\affil[3]{Hosei University, Tokyo, Japan}
\affil[4]{Sorbonne University, Paris, France}

\date{}
\begin{document}
\maketitle

\begin{abstract}
In a population of $n$ anonymous agents, self-stabilizing ranking requires
  the agents to reach distinct ranks in $[n]$ from arbitrary states and to
  keep their ranks forever. For each known population size $n$ and each integer $\rho$ with $2\le\rho\le n$,
  we give a protocol that uses $O(\rho+\log n)$ bits per agent and stabilizes in
  $O(\noverrho\log\rho)$ expected parallel time and
  $O(\noverrho\log n)$ parallel time with high probability. The same bounds
  hold for self-stabilizing leader election by designating the agent of rank~1 as the leader. 
  
  To decide when to reassign ranks, the agents need to detect whether
  two of them hold the same rank. If just one pair shares a rank, waiting
  for those two agents to meet takes $\Theta(n)$ expected parallel time
  under uniformly random interactions. Our detector can discover the
  collision sooner. When an agent interacts with a partner, it can leave
  a record indexed by its rank. Another agent with the same rank may
  then find evidence of an interaction it never had.
  To spread this evidence, agents mix their records. A pair of distributed
  dual bases lets them check the mixed records without introducing false
  alarms when the ranks are distinct and the records are consistent.
  Restricting these checks to groups of $\Theta(\rho)$ consecutive ranks
  trades detection speed for memory.
  The resulting protocol matches or improves the time--space tradeoffs
  of Austin et al.\ (PODC 2025) and Sudo (PODC 2026). 
  Their protocols use $O(\rho^2\log n)$ and $O(\rho\log^2\rho+\log n)$ bits per agent, respectively, compared with our $O(\rho+\log n)$. We also improve Sudo's high-probability stabilization time bound by a factor of $\log\rho$.
\end{abstract}

\section{Introduction}\label{sec:intro}

We improve the time--space tradeoff for self-stabilizing leader election
in population protocols.
In this section, we introduce the population protocol model and the
self-stabilizing leader election problem, review prior work, and present
our results.

\subsection{Population protocols}

Angluin et al.~\cite{AAD+06} introduced the population protocol model at PODC 2004.
A population consists of $n$ anonymous agents that compute by interacting
in pairs. Each agent has a finite set of states, and local computation is free.
At each step, the scheduler chooses an ordered pair $(a,b)$ of
distinct agents uniformly at random, independently of previous choices.
Agent $a$ is the \emph{initiator} and $b$ the \emph{responder}.
Both update their states according to a common deterministic rule that
depends on their current states and their roles in the interaction.
Each agent's state determines its output. In leader election, for example,
the outputs are $L$ (leader) and $F$ (follower). The goal is for one fixed
agent to output $L$ and all others to output $F$ forever.
A \emph{configuration} specifies the state of every agent. The population
has \emph{stabilized} once it reaches a configuration with correct outputs
from which no sequence of interactions can change any agent's output.
We measure space by the number of states per agent, or equivalently by the
$\lceil\log_2 |Q|\rceil$ bits needed to represent a state in a state set~$Q$.
We measure \emph{parallel time} by dividing the number of interactions by~$n$.
This is the average number of times an agent has acted as initiator.
Unless otherwise specified, time means parallel time. We bound the time to
stabilization in expectation and with high probability. A statement holds
\emph{with high probability} (w.h.p.) if, for every fixed $\eta>0$, it holds
with probability at least $1-O(n^{-\eta})$. Constants hidden in asymptotic
notation and any tunable constants in the protocol may depend on $\eta$,
but not on $n$ or on the tradeoff parameter $\rho$.

Time--space tradeoffs were studied extensively between 2015 and 2021 for
leader election~\cite{AG15,AAE+17,GS18,GSU19,SOI+20,BGK20} and exact
majority~\cite{AGV15,AAE+17,BCER17,AAG18,BEF+18,BKKP20,BEF+21,DEG+21}. In leader election,
the two-state protocol
of Angluin et al.~\cite{AAD+06} stabilizes in $O(n)$ expected
time. In 2015, Doty and Soloveichik~\cite{DS15} proved that this is optimal
for protocols with a constant number of states. More states allow faster
elections, subject to two lower bounds. Even with unrestricted memory,
no protocol stabilizes in $o(\log n)$ expected time~\cite{SM20}, while no protocol with at most $\tfrac12\log_2\log_2 n$ states stabilizes within 
$o(n/\operatorname{polylog} n)$ expected time~\cite{AAE+17}.
Berenbrink, Giakkoupis, and Kling~\cite{BGK20} matched both bounds with a
protocol using $O(\log\log n)$ states and $O(\log n)$ expected time.
For exact majority, Doty et al.~\cite{DEG+21} achieved the optimal $O(\log n)$ expected stabilization time using $O(\log n)$ states per agent.

\subsection{Self-stabilizing leader election}

In \emph{self-stabilizing leader election} (SS-LE), the protocol must elect a
unique leader with probability one from every initial configuration.
This includes extremely challenging configurations in which all
agents are followers. 
Since the protocol must always stabilize with a unique leader, the protocol must still be able to create a leader from such configurations.
This rules out many natural approaches to solving the problem.
For example, simple heartbeat rules, where a lack of communication from a leader leads to the promotion of a follower, cannot guarantee stabilization.
Even after a unique leader has emerged, the followers may interact only with each other long enough for one of them to time out and become a second leader.
The probability of this event may be extremely small, but it is positive.
In fact, this behavior prevents any protocol from solving SS-LE for two distinct population sizes~\cite{AAF+08,CIW12,SOK+20}.
To see this, suppose that some protocol works for populations of size $n$ and $n'>n$.
We may take a stable configuration with $n'$ agents and choose $n$ of its follower agents.
Their states form a valid initial configuration for the protocol on a population of size $n$ and so left to their own devices they must elect a leader.
As the same sequence of interactions causing such a promotion is possible in a population of size $n'$, it must be possible to elect a second leader, if the real leader remains idle for too long.
This contradicts the stability of the initial configuration.

Several approaches address this impossibility. Some protocols assume an
oracle that detects the presence of a leader~\cite{FJ06,BBB13}. Others
restrict which pairs of agents can interact, for example by arranging the
agents on a ring~\cite{CC19,YSM21,YSO+23} or, more generally, on a
$k$-regular graph for a fixed degree $k$~\cite{CC20}. A third approach relaxes the specification.
In \emph{loosely stabilizing} leader election, the population must recover
quickly and keep a unique leader for a long but finite expected
time~\cite{SNY+12,SOK+20,SEIM21}. Here we retain permanent stabilization
on the complete graph and allow the transition rule to depend on the exact
population size~$n$, as in~\cite{CIW12,BCC+21,BEG+25,GGS25,ABF+25,Sud26}.

The known time--space bounds in this setting come from protocols for
\emph{self-stabilizing ranking} (SS-RK). In this problem, every agent outputs
a rank in $[n]=\{1,\ldots,n\}$ and, starting from any configuration, the
agents must stabilize with distinct ranks. This problem generalizes the leader election problem as the agent of rank~1 can then
serve as the unique leader.\footnote{An SS-LE protocol need not assign
stable ranks~\cite{BCC+21}. However, to our knowledge, this distinction has not
led to a better time or space bound for SS-LE.}
Ranking explains how knowing $n$ helps detect the absence of a leader.
If rank~1 is missing, then $n$ agents share at most $n-1$ distinct ranks.
Two agents must therefore hold the same rank, a situation we call a
\emph{rank collision}.
If linear expected time is acceptable, it suffices for the two agents
in each interaction to check whether their ranks are equal.
Indeed, any fixed pair of agents with the same rank meets with
probability $1/\binom{n}{2}=\Theta(n^{-2})$ at each step. The expected
wait for that pair to meet is therefore $\Theta(n^2)$ interactions, or
$\Theta(n)$ parallel time.

\begin{table}[t]
  \centering
  \caption{SS-RK protocols for known $n$. Each also
    solves SS-LE. Time is measured in parallel time. The lower bounds
    apply even to SS-LE. In the w.h.p.\ column, they bound the time
    required for a high-probability guarantee.}\label{tab:protocols}
  \small
  \setlength{\tabcolsep}{3.5pt}
  \renewcommand{\arraystretch}{1.17}
  \begin{tabular*}{\linewidth}{@{\extracolsep{\fill}}llccc@{}}
    \toprule
    & & \multicolumn{2}{c}{Stabilization time} & \\
    \cmidrule(lr){3-4}
    Protocol & Parameter & Expected & W.h.p. & States per agent \\
    \midrule
    \multicolumn{5}{@{}l}{\emph{Silent protocols}}\\
    \cite{CIW12} & --- & $O(n^2)$ & $O(n^2)$ & $n$\\
    \cite{BCC+21} & --- & $O(n)$ & $O(n\log n)$ & $O(n)$\\
    \cite{BEG+25} & --- & $O(n\log n)$ & $O(n\log n)$ & $n+O(\log^2 n)$\\
    \cite{GGS25} & --- & $O(n\log n)$ & $O(n\log n)$ & $n+O(\log n)$\\
    \cite{GGS25} & --- & $O(n^{7/4}\log^2 n)$ & $O(n^{7/4}\log^2 n)$ & $n+1$\\
    \addlinespace
    Lower bounds & --- & $\Omega(n)$~\cite{BCC+21} & $\Omega(n\log n)$~\cite{BCC+21} & $\ge n$~\cite{CIW12}\\
    \midrule
    \multicolumn{5}{@{}l}{\emph{Non-silent protocols}}\\
    \cite{BCC+21} & $\rho=\Theta(1),\ \rho\ge1$ & $O(\rho\,n^{1/(\rho+1)})$ & $O(\rho\,n^{1/(\rho+1)}\log n)$ & $2^{O(n^\rho\log n)}$\\
    \cite{BCC+21} & $\rho=\Theta(\log n)$ & $O(\log n)$ & $O(\log n)$ & $2^{O(n^\rho\log n)}$\\
    \cite{ABF+25} & $1\le\rho<n/2$ & $O\!\left(\noverrho\log n\right)$ & $O\!\left(\noverrho\log n\right)$ & $2^{O(\rho^2\log n)}$\\
    \cite{Sud26} & $2\le\rho\le\sqrt n$ & $O\!\left(\noverrho\log\rho\right)$ & $O\!\left(\noverrho\log\rho\log n\right)$ & $2^{O(\rho\log^2\rho+\log n)}$\\
    \textbf{This work} & $2\le\rho\le n$ & $O\!\left(\noverrho\log\rho\right)$ & $O\!\left(\noverrho\log n\right)$ & $2^{O(\rho+\log n)}$\\
    \addlinespace
    Lower bounds & --- & $\Omega(\log n)$ & $\Omega(\log n)$ & $\ge n$~\cite{CIW12}\\
    \bottomrule
  \end{tabular*}
\end{table}

Cai, Izumi, and Wada~\cite{CIW12} gave the first SS-RK protocol and proved
that even SS-LE requires at least $n$ states per agent. Their protocol uses
exactly $n$ states, one for each rank. When two agents of rank $s$ meet,
one changes its rank to $(s\bmod n)+1$. Agents with different ranks keep them. Burman et al.~\cite{BCC+21} showed that this protocol
takes $\Theta(n^2)$ expected time in the worst case. They also gave three
faster protocols, summarized in Table~\ref{tab:protocols}.\footnote{For ease
of comparison, we write $\rho$ for the parameter of each protocol.}
The first uses $O(n)$ states and takes $O(n)$ expected time. The other
two use trees to record evidence of rank collisions. For any fixed depth
$\rho\ge1$, the expected time drops to $O(\rho n^{1/(\rho+1)})$.
At depth $\Theta(\log n)$, the protocol stabilizes in $O(\log n)$ time
both in expectation and w.h.p. These two protocols use
$O(n^\rho\log n)$ bits per agent.

The jump in memory reflects a difficulty of sublinear-time
stabilization. 
When just one pair of agents has the same rank, the protocol must be able to detect the collision before they meet. 
This requires agents to indirectly detect the existence of a collision without generating false alarms after stabilization.
Furthermore, such a system must work from any initial configuration, and in particular prevent corrupt verification data from triggering a ``false alarm'' after a long time has passed.
Due to these constraints, constructing such detection systems remains to date the central challenge in the design of sublinear-time SS-LE algorithms.
In particular, these systems are typically extremely memory hungry and so a focus has been placed on improving their efficiency.
Burman et al.\ asked whether SS-LE could achieve $o(n)$ expected time with only $2^{o(n)}$
states.
This question was resolved independently by Austin et al.~\cite{ABF+25} and Sudo~\cite{Sud26} using two very different algorithms.
For $1\le\rho<n/2$, the protocol of Austin et al. uses $2^{O(\rho^2\log n)}$ states
and stabilizes in $O(\noverrho\log n)$ time both in expectation and
w.h.p. For example, $\rho=\lceil\log^2 n\rceil$ gives $O(n/\log n)$
time with $2^{O(\log^5 n)}$ states.
The protocol of Sudo is considerably more space efficient, able to obtain sublinear time using only polynomially many states.
For $2\le\rho\le\sqrt n$, his protocol uses $2^{O(\rho\log^2\rho+\log n)}$ states and stabilizes in
$O(\noverrho\log\rho)$ expected time.
However, due to its reliance on some verifying agent meeting both members of a rank collision, the technique does not easily extend below time $\Omega(\sqrt{n}\log(n))$.
Thus, these two results are complementary, and partition the landscape of sublinear time SS-LE into two regimes.
For stabilization times between $\Theta(\sqrt{n}\log(n))$ and $o(n)$, the protocol of Sudo is much more memory efficient.
However, for times between $O(\log{n})$ and $o(\sqrt{n}\log(n))$, the protocol of Austin et al.\ remained the state of the art.
The algorithm we present in this paper improves over both of these results for $\rho = \omega(1)$, and at least matches across the entire regime.

However, this is not the only line of work investigating time--space tradeoffs in SS-LE.
Another asks how quickly a protocol can stabilize with only a few states beyond the minimum of $n$. 
Berenbrink et
al.~\cite{BEG+25} achieved $O(n\log n)$ time w.h.p.\ with
$n+O(\log^2 n)$ states. G\k{a}sieniec, Grodzicki, and
Stachowiak~\cite{GGS25} obtained the same time with $n+O(\log n)$
states and $O(n^{7/4}\log^2 n)$ time w.h.p.\ with just $n+1$ states.
With exactly $n$ states, they also gave a protocol that stabilizes in
$O(\min\{kn^{3/2},n^2\log^2 n\})$ time w.h.p.\ when $k$ ranks are
initially missing. These protocols are \emph{silent}, meaning that eventually every
agent stops changing state.
Since every silent SS-LE protocol requires
$\Omega(n)$ expected time
and any high-probability upper bound on its stabilization time is $\Omega(n\log n)$~\cite{BCC+21}, these protocols are asymptotically time and space optimal.

For non-silent SS-LE, the only lower bounds we know of are
$\Omega(\log n)$ expected stabilization time and $n$ states per
agent~\cite{CIW12}.\footnote{Non-self-stabilizing leader election starts from a
prescribed initial configuration. In SS-LE, an adversary may choose any
initial configuration, including one in which every agent outputs leader.
Each agent keeps that output until its first interaction, so at least
$n-1$ distinct agents must participate before a unique leader can remain.
By the coupon collector argument, this takes $\Omega(\log n)$ expected
parallel time.}
Thus a large gap remains between the known upper and lower bounds on
the time--space tradeoff.

\subsection{Our contribution}

We improve the time--space tradeoff for non-silent SS-RK and hence for
SS-LE by giving the following protocol.

\begin{theorem}\label{thm:main}
  For every $n\ge2$ and integer $2\le\rho\le n$, there is a deterministic
  population protocol that solves SS-RK using
  $O(\rho+\log n)$ bits per agent. From every initial configuration its
  expected stabilization time is $O(\noverrho\log\rho)$, and its
  stabilization time is $O(\noverrho\log n)$ w.h.p.  
\end{theorem}

Our protocol matches or improves every time--space tradeoff obtained by
Austin et al.~\cite{ABF+25} and Sudo~\cite{Sud26}, using only
$O(\rho+\log n)$ bits per agent. For every $\rho=\omega(1)$ in the
respective parameter ranges, at least one bound improves strictly.
Compared with \cite{ABF+25}, our bit bound is asymptotically smaller,
since $\rho+\log n=o(\rho^2\log n)$.
Compared with \cite{Sud26}, we match the
expected time bound and improve the high-probability time bound in
Table~\ref{tab:protocols} by a factor of $\log\rho$.
For example,
at $\rho=\Theta(\log n)$ we obtain $O(n\log\log n/\log n)$ expected time
with polynomially many states. At $\rho=n$, we attain the optimal
$O(\log n)$ time with $O(n)$ bits per agent, improving the
$O(n^2\log n)$ bit bound of Austin et al.\ for the same time.

The rank-assignment procedure also improves the tradeoff for ranking from
a common initial state. G\k{a}sieniec et al.~\cite{GJLL25} assign distinct
names in $[2n]$ in $O(\log n)$ time w.h.p.\ using $O(n)$ states.
For the exact range $[n]$, they also give a protocol with $O(n)$ states
and $O(n)$ expected time. Sudo~\cite{Sud26} assigns ranks in $[n]$ in
$O(\sqrt n\log n)$ time w.h.p.\ using $O(\log n)$ bits per agent.
Austin et al.~\cite[Appendix~D]{ABF+25} give a ranking procedure with
$O(\noverrho\log n)$ time w.h.p.\ and $O(\rho\log n)$ bits per agent.
They also observe that storing the entire set of names in $[2n]$ gives
$O(\log n)$ time using $O(n)$ bits. We can instead process the names in
intervals of width $\rho$. For $\sqrt n<\rho\le n$, this yields the same
$O(\noverrho\log n)$ time bound using $O(\rho)$ bits, with no designated
leader (Corollary~\ref{cor:rank-no-leader}). For example,
$\rho=\lfloor n^{3/4}\rfloor$ gives $O(n^{1/4}\log n)$ time w.h.p.\ with
$O(n^{3/4})$ bits per agent.

Our main technical contribution is a rank-collision detector based on
linear algebra. To our knowledge, this is the first use of distributed
dual bases for collision detection in population protocols.
To illustrate how the detector works, we consider the case $\rho=n$.
Each agent $x$ stores four column vectors
$c_x,u_x,v_x,w_x\in\Z^n$. All arithmetic is modulo five.

Consider first a simple detector that uses only the $c$- and $u$-vectors.
For any two distinct agents $a,b$, it expects
\[
  c_b[a.\rank]=u_a[b.\rank],
\]
where $a.\rank$ denotes the rank of $a$. A discrepancy raises an alarm
when the two agents meet.
If the checks pass and $a$ is the initiator, $a$ increments
$u_a[b.\rank]$ and $b$ increments $c_b[a.\rank]$, each by one.
If another agent $x$ has the same rank as $a$, then $c_b[x.\rank]$
is the very entry that $b$ just incremented, while $u_x[b.\rank]$ is unchanged.
Thus $x$ can detect the discrepancy when it meets $b$.
Even with distinct ranks, corrupt initial records can trigger an alarm.
Such a false alarm is harmless because it triggers a reset
in which the agents reassign ranks and initialize their records.
Once the ranks are distinct and the records consistent, every interaction
preserves consistency. The limitation is speed. Detecting a single
collision indirectly requires a common interaction partner for the two
agents with the same rank. The birthday paradox suggests a wait on the
order of $\sqrt n$ parallel time for such a partner.

To spread the evidence beyond common partners, we mix the records of
each interacting pair after it updates its records, using the rule
\[
  [c_a\ c_b]\gets[c_a+2c_b\quad 2c_a+c_b].
\]
At first glance, mixing seems to defeat the very purpose of the check.
A single mixing step can destroy the equality
$c_b[a.\rank]=u_a[b.\rank]$ even when all ranks are distinct and the
records agree beforehand. With the old check, the detector could thus
raise an alarm over a discrepancy of its own making.

We use the auxiliary $v$-vectors to change the equality the agents check
and the $w$-vectors to change how they update their records. As we show
in Section~\ref{sec:one}, the two families of vectors form dual bases
when the records are consistent, and the resulting invariant survives mixing.

\subsection{Overview}
Our SS-RK algorithm continually runs a detector during verification.
It checks for \emph{rank collisions}, where two agents hold the same rank,
and raises an alarm when it detects one. Inconsistent verification data
can also trigger an alarm. An alarm initiates a reset that spreads
throughout the population within $O(\log n)$ parallel time w.h.p.
Agents suspend the detector during the reset and subsequent rank
reassignment. The rank-assignment procedure elects a temporary leader
to coordinate the assignment of new ranks. Each agent delays its return
to verification to allow time for rank assignment. When it resumes
verification, it initializes its verification data for its current rank.
We use the reset and role-switching mechanisms of Burman et
al.~\cite{BCC+21} and Austin et al.~\cite{ABF+25} to coordinate these
stages, as described in Section~\ref{sec:composition}. Our technical contributions are the detector
and rank-assignment procedures that together achieve the stated
time--space tradeoff as a function of $\rho$.

As in \cite{ABF+25}, the detector partitions the rank range $[n]$ into blocks of
$\Theta(\rho)$ possible ranks. Each agent belongs to the block containing
its current rank, and the detector runs only when two agents in the same
block interact. The number of agents in a block need not equal its
width when ranks collide. More populous blocks have more frequent
internal interactions, which leads to faster detection bounds in global
parallel time. When $\rho=n$, all $n$ agents belong to a single block.
Section~\ref{sec:one} presents our novel detector for this case and analyzes
its detection time from arbitrary verification data.
Section~\ref{sec:blocks} then derives the
bounds for smaller blocks as a corollary of this analysis.

The rank-assignment procedure in Section~\ref{sec:rank-assignment} has two
branches. Starting in the same prescribed state, the agents obtain
distinct ranks within $O(\noverrho\log n)$ parallel time w.h.p.\
(Corollary~\ref{cor:rank-no-leader}).
For $\sqrt n<\rho\le n$, we first use the naming algorithm of
G\k{a}sieniec et al.~\cite{GJLL25} to obtain distinct temporary names in
$[2n]$. We then scan these names in intervals using a reusable
$\rho$-bit bitmap and convert them into ranks in $[n]$ within
$O(\noverrho\log n)$ parallel time.
For $2\le\rho\le\sqrt n$, we use Sudo's rank-assignment
procedure~\cite{Sud26} to assign all ranks within $O(\sqrt n\log n)=O(\noverrho \log \rho)$ parallel time\footnote{
For $3\le\rho\le\sqrt n$, monotonicity of $x/\log x$ on $[3,\infty)$
gives $\sqrt n\log n\le2\noverrho\log\rho$.
For $\rho=2$, the bound follows from $\sqrt n\ln n\le 2n$.
} using $O(\log n)$ bits per agent.

\section{The dual-basis detector with one block}\label{sec:one}
Throughout this section, take $\rho=n$.
All $n$ agents belong to one block, so every interacting pair runs the detector.
Each agent $a$ stores its rank in $a.\rank\in[n]$. This value stays
fixed until the first alarm.
The goal is to eventually raise an alarm whenever a rank collision exists.
An alarm may also be raised if the ranks are distinct but the verification
data are inconsistent. Once the ranks are distinct and the data are
consistent, no alarm is ever raised.

To make the role of dual bases easier to see, we first present a simpler
detector in Section~\ref{sec:unmixed}. It builds on the idea behind the
depth-one detector of Burman et al.~\cite{BCC+21}, where a common
interaction partner can reveal that two agents have the same name.
Section~\ref{sec:mixed} then shows
how to speed up detection by mixing records across agents and using dual
bases to update and check the mixed records.

\subsection{A simple detector with two records}\label{sec:unmixed}
Each agent $a$ stores two $n$-dimensional column vectors $u_a,c_a\in\Z^n$.
For each rank $i$, the entries $u_a[i]$ and $c_a[i]$ are intended to count,
modulo five, the interactions with agents of rank $i$ in which $a$ was
the initiator and the responder, respectively. Their initial values
may be arbitrary.
At each interaction, the two agents check their records and, if no alarm
is raised, update them. When two agents have the same rank, their updates
can create inconsistencies that a third agent can detect, even before
the two agents meet.

Think of an interaction with initiator $a$ and responder $b$ as a
\emph{write} from $a$ to $b$. Before writing, the agents raise an alarm
if they have the same rank. 
They also check, for each $(x,y)\in\{(a,b),(b,a)\}$, whether
\[
  u_x[y.\rank]=c_y[x.\rank].
\]
A failed check gives an alarm. If all checks pass, the write from $a$
to $b$ performs the updates
\[
  u_a[b.\rank]\gets u_a[b.\rank]+1,
  \qquad
  c_b[a.\rank]\gets c_b[a.\rank]+1.
\]
The records are \emph{consistent} if the equality checked above holds for
all distinct agents $x,y$. When the ranks are distinct, each
write increments both sides of exactly one of these equalities and
leaves the others unchanged. Thus every write preserves consistency.

To illustrate how a third agent can reveal a rank collision, suppose
that all records are initially zero and that two distinct agents $a,b$
have rank $i$. If the first interaction is a write from $a$ to an agent
$x$ of a different rank, then $c_x[i]=1$, whereas $u_b[x.\rank]=0$.
If the next interaction is between $b$ and $x$, this mismatch raises an
alarm before $a$ and $b$ meet.

The birthday-paradox heuristic suggests $O(\sqrt n)$ expected parallel
time to detect a rank collision via a common interaction partner.
The harder case for this detector, however, is when all ranks are distinct
but the initial records are inconsistent. Raising an alarm can then take
$\Theta(n)$ expected parallel time in the worst case: if all entries are
initially zero except $c_y[x.\rank]=1$ with $x\ne y$, the alarm is raised
only when $x$ and $y$ meet.

The detector introduced in the next subsection overcomes this limitation by propagating evidence of an inconsistency through the population. Lemma~\ref{lem:one} shows that it raises an alarm within $O(\log n)$ parallel time, both in expectation and with high probability, whenever two agents have the same rank or the ranks are distinct but the verification data are inconsistent.

\subsection{Mixing records with dual bases}\label{sec:mixed}

To speed up detection, we mix the records of the two interacting agents.
We use the following matrices over $\Z$:
\[
  H=\begin{pmatrix}1&2\\2&1\end{pmatrix},\qquad
  H'=H^{-\top}=(H^{-1})^\top=\begin{pmatrix}3&4\\4&3\end{pmatrix}.
\]
After each write from the initiator $a$ to the responder $b$,
the two agents mix their $c$-vectors as follows:
\[
  [c_a\ c_b]\gets[c_a\ c_b]H
    =[c_a+2c_b\quad c_b+2c_a].
\]
Note that $H$ is invertible\footnote{This is why we work in $\Z$:
over $\mathbb{Z}_3$ we have $\det H=-3\equiv0$, and over $\mathbb{Z}_2$
the matrix $H$ is the identity, so mixing would do nothing. The proof of
Lemma~\ref{lem:duplicate} also uses linear independence, so the entries
must come from a field.} (so that in particular, multiplying any non-zero
vector by $H$ results in another non-zero vector), and that if exactly
one of $c_a$ and $c_b$ is non-zero before mixing, both are non-zero after mixing.\footnote{Additionally, the proofs of Lemmas~\ref{lem:duplicate} and \ref{lem:distinct} use that mixing gives the same result when initiator and responder are swapped.}
Because of this, mixing lets the effects of a write from $a$ to $b$ reach every agent,
including agents that have never met $a$,
within $O(\log n)$ parallel time w.h.p. (Lemma~\ref{lem:observe}).
This propagation enables fast detection of rank collisions, as shown in
Lemma~\ref{lem:one}. When the ranks are distinct, both writes
and mixing must preserve consistency. We achieve this by giving each agent $x$ two auxiliary
vectors $v_x,w_x\in\Z^n$.
After a fresh rank assignment, each agent $a$ initializes its columns as
\begin{equation}\label{eq:init}
  v_a=w_a=e_{a.\rank},\qquad u_a=c_a=0,
\end{equation}
where $e_i$ is the $i$th standard basis vector.
Algorithm~\ref{alg:det} gives the pseudocode for \dualbasedetector{}.
We explain the roles of these vectors below.

In the simple detector, agent $x$ checks its records against those of
another agent $y$ by comparing $c_y[x.\rank]$ with the predicted value
$u_x[y.\rank]=u_x^\top e_{y.\rank}$. In the mixed detector,
we replace $e_{y.\rank}$ with $v_y$, so the predicted value is
$u_x^\top v_y$ (Line~\ref{line:det-check}).
Each interacting agent $x$ also performs a self-check, verifying
$u_x^\top v_x=c_x[x.\rank]$
(Lines~\ref{line:det-pairs}--\ref{line:det-check}).
Whenever a pair mixes its $c$-columns, it mixes its $v$-columns with
the same matrix $H$ (Line~\ref{line:det-mix}).
This simultaneous mixing of the $c$- and $v$-columns ensures that,
for any agent $z$, if
\[
  c_a[z.\rank]=u_z^\top v_a,
  \qquad c_b[z.\rank]=u_z^\top v_b
\]
hold before $a$ and $b$ mix their columns, then both equalities also
hold after mixing by linearity.

We use $w_b$ to update $u_a$ when $a$ writes to $b$
(Line~\ref{line:det-write}).
In the simple detector,
a write from $a$ to $b$ adds one to both $c_b[a.\rank]$ and
$u_a[b.\rank]$. The mixed detector still adds one to $c_b[a.\rank]$,
but it needs a different update to $u_a$: the prediction
$u_a^\top v_b$ must increase by exactly one, while $u_a^\top v_y$
must remain unchanged for every $y\ne b$.
For this purpose, we maintain, for every agent $b$,
\begin{equation}\label{eq:w_safe}
  w_b^\top v_b=1,\qquad w_b^\top v_y=0\quad\text{for all }y\ne b.
\end{equation}
This condition states that the $w$-vectors form the basis dual to
the $v$-vectors.
We can then update
\[
  u_a\gets u_a+w_b.
\]
Indeed, this increases $u_a^\top v_y$ by $w_b^\top v_y$,
which is one for $y=b$ and zero otherwise.

Provided that the ranks are distinct, initialization~\eqref{eq:init} satisfies~\eqref{eq:w_safe}, since
different agents are assigned mutually orthogonal standard basis vectors.
After each write, the interacting agents mix their $w$-columns using
$H'$:
\[
  [w_a\ w_b]\gets[w_a\ w_b]H'.
\]
Together with mixing the $v$-columns by $H$, this update
preserves~\eqref{eq:w_safe}, as shown in Lemma~\ref{lem:safe}.

\begin{algorithm}[t]
  \caption{Dual-basis detection (initiator $a$, responder $b$)}\label{alg:det}
  \Variables{$x.\rank \in [n]$ and columns $u_x,v_x,w_x,c_x \in \Z^n$ at each agent $x$}
  \Initially{after a fresh assignment, use~\eqref{eq:init}}
  \If{$a.\rank=b.\rank$}{report an alarm and return\;}
  \ForEach{$(x,y)\in\{(a,a),(a,b),(b,a),(b,b)\}$\nllabel{line:det-pairs}}{
    \If{$u_x^\top v_y\ne c_y[x.\rank]$\nllabel{line:det-check}}{report an alarm and return\;}
  }
  $u_a\gets u_a+w_b$;\quad $c_b[a.\rank]\gets c_b[a.\rank]+1$\nllabel{line:det-write}\tcp*{write procedure}
  $[v_a\ v_b]\gets[v_a\ v_b]H$;\quad $[c_a\ c_b]\gets[c_a\ c_b]H$;\quad $[w_a\ w_b]\gets[w_a\ w_b]H'$\nllabel{line:det-mix}\tcp*{mixing procedure}
\end{algorithm}

When the ranks are distinct, we index the agents by their ranks and
let $U,V,W,C\in\Z^{n\times n}$ denote the matrices whose $a$th columns
are $u_a,v_a,w_a,c_a$, respectively.
These matrices are used only in the analysis.
\begin{definition}\label{def:config_consistency}
  A configuration is \emph{consistent} if the ranks are distinct
  and the associated matrices satisfy
  \begin{equation}\label{eq:inv}
    W^\top V=I_n,\qquad C=U^\top V.
  \end{equation}
  Any other configuration is \emph{inconsistent}.
\end{definition}
In a consistent configuration, the ranks are distinct and
$u_x^\top v_y=c_y[x.\rank]$ for all agents $x,y$, so every check
in Algorithm~\ref{alg:det} passes and no alarm is raised.

The dual-basis detector must satisfy the following three properties:
(i) if the ranks are distinct, initialization~\eqref{eq:init} yields
a consistent configuration;
(ii) every interaction from a consistent configuration preserves
consistency and raises no alarm; and
(iii) from any inconsistent configuration, the detector raises an alarm
within $O(n\log n)$ interactions with high probability.
We first establish properties (i) and (ii) in Lemma~\ref{lem:safe}.

\begin{lemma}[Safety]\label{lem:safe}
  If the ranks are distinct, initialization~\eqref{eq:init} yields
  a consistent configuration. From any consistent configuration,
  every interaction of Algorithm~\ref{alg:det} produces another
  consistent configuration and raises no alarm.  
\end{lemma}

\begin{proof}
  Initialization~\eqref{eq:init} gives $W=V=I_n$ and $C=U=0$,
  which satisfy~\eqref{eq:inv}.
  Now consider an interaction with initiator $a$ and responder $b$
  in an arbitrary consistent configuration. All checks pass because
  the ranks are distinct and $C=U^\top V$.
  The write adds $w_b$ to column $a$ of $U$ and one to entry $(a,b)$ of $C$.
  Since $w_b^\top V=e_b^\top$, the product $U^\top V$ increases by one
  exactly at entry $(a,b)$. Since $V$ and $W$ are unchanged,
  the write preserves both identities in~\eqref{eq:inv}.

  For the subsequent mixing step, let $P$ be the $n\times n$ identity
  matrix with the submatrix on rows and columns $a,b$ replaced by $H$.
  The updates are $C'=CP$, $V'=VP$, and $W'=WP^{-\top}$,
  with $U$ unchanged. Hence
  \begin{align*}
    C' &= CP=U^\top VP=U^\top V',\\
    (W')^\top V' &= (WP^{-\top})^\top VP
      =P^{-1}(W^\top V)P=I_n.
  \end{align*}
  Thus mixing also preserves consistency.  
\end{proof}

We now turn to property (iii), the time bound for raising an alarm from
an inconsistent configuration, which we state formally in the following lemma.
Its proof takes up the remainder of the section.

\begin{lemma}[detection time, single block]\label{lem:one}
  From any inconsistent configuration, Algorithm~\ref{alg:det} raises
  an alarm within $O(n\log n)$ interactions 
  both in expectation and with high probability.  
\end{lemma}

A direct analysis of the evolution of the underlying matrix process appears quite complex, and is fortunately unnecessary.
We are able to avoid this by making use of \emph{residual rows} which capture the difference between the values predicted by an agent and the actual values present in the population.
Formally, for a fixed agent $b$, define its residual row $d=(d_x)_x$ by
\begin{align}
d_x=c_x[b.\rank]-u_b^\top v_x,
\label{eq:residual}
\end{align}
where the coordinates are indexed by the physical agents in an arbitrary fixed order. When $b$ interacts with an agent $x$, it raises an alarm if $d_x\ne0$ or $d_b\ne0$.
Even tracking the evolution of these residual rows is far from trivial, so instead much of our analysis will focus on the difference between pairs of these rows, over schedules that differ only in a single interaction.
As we will demonstrate, the difference between such pairs evolves only through the mixing process, which is much easier to analyze.

We first analyze a nonzero auxiliary row vector evolving by mixing alone. The following lemma bounds the time until a fixed agent observes a nonzero entry of this vector. This lemma will be a key tool for bounding how quickly an agent observes the difference between the residual rows of two executions whose schedules differ only in the orientation of a single interaction.

\begin{lemma}\label{lem:observe}
Fix an agent $b$. Let $z\in\Z^{1\times n}$ be an auxiliary row vector used only for analysis, with an arbitrary nonzero initial value.
The vector $z$ has one entry $z_x$ for each agent $x$, with the entries arranged in an arbitrary fixed order.
Whenever agents $x$ and $y$ interact, update
\[
  [z_x\ z_y]\gets [z_x\ z_y] H = [z_x+2z_y\quad 2z_x+z_y].
\]
An interaction between $x$ and $y$ is \emph{successful} if $b\in\{x,y\}$ and at least one of $z_x,z_y$ is nonzero before the update.
  Then, a successful interaction occurs within $O(n \log n)$ interactions w.h.p.
\end{lemma}

\begin{proof}
  Let $T$ be the number of interactions until the first success.
  If initially $z_b\neq 0$, the first interaction involving $b$ succeeds. Hence, for any constant $\eta \ge 1$ and every integer $t\geq \eta n \ln n$, we have 
  \[\Pr(T>t)=  
  (1-2/n)^t\leq e^{-2t/n}\leq n^{-2\eta},
  \] as desired.
  Otherwise, $z_b$ remains zero until success: interactions not involving $b$ leave $z_b$ unchanged, while any interaction involving $b$ before success mixes two zero entries.
  Let $\mathcal F_t$ be the
  history of the first $t$ interactions and $s_t$ the number of nonzero
  entries in $z$ (i.e., the size of $z$'s support)
  after them. Define $\Phi_t=1/s_t$ when $T>t$ and $\Phi_t=0$
  otherwise, and put $N=n(n-1)$. Invertibility of the update gives
  $1\le s_t\le n-1$ before success.

  Conditional on $\mathcal F_t$ with $T>t$ and $s=s_t$, the next interaction
  succeeds with probability $2s/N$, or increases $s$ without succeeding
  with probability $2s(n-s-1)/N$. A decrease of $s$ is by one and has
  probability at most $s(s-1)/N$; its contribution to the expected increase
  of the potential is therefore at most $1/N$ (and is zero when $s=1$). Hence
  \[
    \mathbb E[\Phi_t-\Phi_{t+1}\mid\mathcal F_t]
    \ge \frac2N+\frac{2(n-s-1)}{(s+1)N}-\frac1N
    =\frac{2n-s-1}{(s+1)N}
    \ge \frac{\Phi_t}{n},
  \]
  where the last inequality is equivalent to $(s-1)(n-s-1)\geq 0$, which holds since $1\leq s \leq n-1$ before success.
  Since $\Phi_0\le1$, iteration gives
  $\mathbb E[\Phi_t]\le(1-1/n)^t$.
  On $T>t$ we have $\Phi_t\ge1/(n-1)$, so by Markov's inequality
  \[
    \Pr(T>t)=\Pr(\Phi_t \geq 1/(n-1))\le(n-1)\mathbb E[\Phi_t]\le (n-1)(1-1/n)^t.
  \]
  For any constant $\eta\ge1$, taking $t\ge(\eta+1)n\ln n$ gives $\Pr(T>t)\le(n-1)n^{-\eta-1}\le n^{-\eta}$, as desired. 
\end{proof}

We now bound the time to an alarm, first for rank collisions (Lemma~\ref{lem:duplicate}) and then for inconsistent verification
data with distinct ranks (Lemma~\ref{lem:distinct}).
While technically quite different, the two proofs share a high level strategy consisting of two key components.
The first component consists of embedding a random bit string into the schedule such that the execution of the protocol forms an injection from these bit-strings to the set of residual matrices at the end of sampling.
While the precise details differ between proofs, the overall technique here is to sample an interaction schedule, but leave the orientation of $k$ carefully chosen marked interactions hidden to form our random bits.

In the second component, we show that all but at most one of these residual matrices will trigger an alarm without ever revealing the random bits.
In particular, we consider the difference between these residual matrices and find that this difference evolves according to the row process described in Lemma~\ref{lem:observe} and so this difference would quickly be observed in one of the two parallel schedules.
This allows us to employ counting arguments to show that with high probability at most one of these possible residual matrices can fail to produce an alarm.
Since the residual matrices are determined by the injection of a uniformly random bit string, the scheduler choosing this matrix is extremely unlikely.

\begin{lemma}\label{lem:duplicate}
  Starting from any configuration where two agents share the same rank, the detector raises an alarm within $O(n\log n)$ interactions
  w.h.p.
\end{lemma}

\begin{proof}  
  Fix two distinct agents $a,b$ with $a.\rank=b.\rank=i$.
  For the analysis, keep the ranks fixed and continue the vector updates
  even after an alarm.
Let $d=(d_x)_x$ be the residual row for $b$, as defined in \eqref{eq:residual},
with coordinates indexed
by physical agents in an arbitrary fixed order.  
  Observe that when $b$ interacts with an agent $x$, an alarm is raised if
  either $d_x\ne0$ or $d_b\ne0$.   
  Write $e_x^\top$ for
  the standard unit row at coordinate $x$. Thus $e_x^\top\ne e_y^\top$
  for distinct agents $x,y$, even if they share the same rank.

  Our strategy here consists of two main components.
  In the first, we show how to embed uniformly random bits into the first $O(n\log{n})$ interactions of the scheduler in such a way that   
  different bit strings produce different residual rows at the end of sampling.
  In the second, we show that with high probability, all but at most one of these residual rows will result in an alarm being raised within a further $O(n\log{n})$ interactions.
  In combination, since the identity of this one safe row is independent of our random bits, we obtain that the probability of not raising an alarm is extremely small.
  
    As a warm up, we shall first give the same argument for a single random bit.
  Suppose $a$ meets an agent $x$. If $x.\rank=i$, an alarm is immediate.
  Otherwise, conditional on the unordered pair $\{a,x\}$, the two
  orientations are equally likely, independent of the past and future
  scheduler choices.
  Since neither $a$ nor $x$ is $b$, the write leaves $u_b$ unchanged;
  it also leaves all $v$-vectors unchanged. If $a$ is the initiator, it increments $c_x[i]$, adding $e_x^\top$ to $d$. If $a$ is the responder, it increments $c_a[x.\rank]$, which does not affect $d$ because $x.\rank\ne i$.
  Now consider how these two executions, differing only at the orientation of this one interaction, evolve under an otherwise identical schedule of interactions.
  Their $v$- and $w$-vectors have identical trajectories because mixing
  is independent of orientation. Their $u_b$-vectors also remain identical:
  the reversed interaction does not involve $b$, and all later updates
  use identical $w$-vectors. Consequently, every subsequent write adds the
  same increment to both residual rows. Their difference, initially
  $e_x^\top$ before mixing, evolves by mixing alone and remains nonzero
  because mixing is invertible.
  We call this evolving difference the contribution of the interaction's
  orientation; it depends only on the unordered pairs.

  By Lemma~\ref{lem:observe}, $b$ observes a nonzero entry of this
  difference within $O(n\log n)$ further interactions w.h.p.
  At such an observation, at least one of the two executions fails a check.
  Since the orientation is an independent fair choice, this gives an alarm
  with probability at least $1/2-n^{-\Omega(1)}=\Omega(1)$. The first interaction involving $a$ also
  occurs within $O(n\log n)$ interactions with high probability, so the
  same constant-probability guarantee holds within $O(\log n)$ parallel
  time from the initial configuration.

    However, sampling only a single random bit is under-ambitious.
  Fix any constant $\eta>0$ and take $k=\lceil \eta\log_2 n\rceil$. We now raise the success probability to
  at least $1-O(n^{-\eta})$ within $O(n\log n)$ interactions by performing a similar argument sampling $k$ independent random bits.
    For the analysis, we maintain
  a set $S$ of at most $k$ linearly independent row vectors\footnote{
  A \emph{linear combination} of the rows in $S$ is a sum
  $\sum_{z\in S}\lambda_z z$, with coefficients $\lambda_z\in\Z$.  
  The rows are \emph{linearly independent}
  if none is a linear combination of the others.
  }, where initially $S=\emptyset$.  
  At an interaction between agent $a$ and an agent $x$ with $x.\rank\ne i$,
  we \emph{mark} the interaction if $e_x^\top$ cannot be expressed as a linear
  combination of the current rows in $S$.
  For a marked interaction, add the new contribution before mixing:
  \[
    S\gets S\cup\{e_x^\top\}.
  \]
  At every interaction between agents $p,q$, update each row $z\in S$ by
  \[
    (z_p,z_q)\gets(z_p+2z_q,\,2z_p+z_q),
  \]
  leaving its other entries unchanged. This update applies to all rows,
  including any newly added row, and also to interactions not involving $a$.
  We stop marking after $k$ marks or when $a$ meets another agent of rank~$i$.
  The rule for adding rows and the invertibility of mixing preserve linear
  independence. In particular, mixing neither removes nor merges rows,
  so $|S|$ always equals the number of marks.
  Finally, and crucially, the choice of which interactions to mark depends only on the unoriented schedule and so is independent of the orientation of each marked interaction.

  We present a hopefully illustrative example of these updates in Table~\ref{tab:marked-rows}. Note that the third
  interaction is not marked because, in the displayed coordinates,
  $(0,1,0)=2(4,0,0)+(2,1,0)$ over $\Z$, even though $(0,1,0)$ is not
  itself in $S$. The fourth interaction changes the rows without adding
  a row, since $a$ does not participate.

  \begin{table}[htbp]
    \centering
    \caption{Evolution of $S$ in an example. The agents $a,x,y$ have
      distinct ranks. Rows are displayed in coordinates $(a,x,y)$;
      all other entries are zero. Arithmetic is modulo five.}
    \label{tab:marked-rows}
    \small
    \begin{tabular}{c c c l}
      \toprule
      Step & Interacting pair & Marked? & $S$ after mixing \\
      \midrule
      0 & --- & --- & $\emptyset$ \\
      1 & $\{a,x\}$ & Yes & $\{(2,1,0)\}$ \\
      2 & $\{a,x\}$ & Yes & $\{(4,0,0),(2,1,0)\}$ \\
      3 & $\{a,x\}$ & No  & $\{(4,3,0),(4,0,0)\}$ \\
      4 & $\{x,y\}$ & No  & $\{(4,3,1),(4,0,0)\}$ \\
      5 & $\{a,y\}$ & Yes & $\{(1,3,4),(4,0,3),(2,0,1)\}$ \\
      \bottomrule
    \end{tabular}
  \end{table}

  For some $\tau=O(n\log n)$, with probability at least $1-O(n^{-\eta})$,
  either $a$ meets another agent of rank~$i$ or we obtain $k$ marks
  within the first $\tau$ interactions.
  Indeed, before $k$ marks, at most $|S| < k$ standard unit rows can be
  expressed as linear combinations of $S$, since the standard unit rows
  are linearly independent.
  Therefore, until either event occurs, the probability that the next
  interaction is marked or pairs $a$ with another agent of rank~$i$ is at least
  $
    \frac{2}{n}\cdot (1-\frac{k}{n-1})\ge\frac{1}{n}
  $
  for sufficiently large $n$, so the claim follows from binomial domination and the Chernoff bound.

  Reveal only the sequence of unordered pairs in the first $\tau$ interactions.
  If $a$ meets another agent of rank~$i$, an alarm is guaranteed by that
  interaction, regardless of its orientation. We may therefore restrict
  attention to sequences with no such meeting and $k$ marks, since the
  probability of neither event is $O(n^{-\eta})$. For each such sequence,
  reveal the orientations of the unmarked interactions. The $k$ marked
  orientations remain independent fair bits.
  Since the rows of $S$ are linearly independent and $b$'s residual row at time $\tau$ is equal to a fixed row, determined by the partially revealed schedule, plus the sum of the rows of $S$ multiplied by their corresponding unrevealed random bit, it follows that each choice of bit string produces a unique residual row at time $\tau$.
  Equivalently, the evolution of the partially revealed execution forms an injection from the set of bit strings to the set of residual rows at time $\tau$.

  We have our first component, and so it remains to show our second component that very few of these residual rows fail to produce an alarm.
  The gist of this approach is a counting argument based on the process described in Lemma~\ref{lem:observe}.
  Observe that we may precisely determine the set $R$ of possible residual rows at time $\tau$ based on the partially revealed schedule up until that round.
  For each distinct pair of rows, $r_1, r_2 \in R$, we define their mutual residual to be $r_1-r_2$ and note that in future interactions these mutual residuals: (i) are and remain non-zero and (ii) evolve only by mixing.
  We may therefore apply Lemma~\ref{lem:observe}, to find that for each of the $\approx2^{2k}=O(n^{2\eta})$ mutual residuals the probability that $b$ does not observe a difference between the two residual rows within $O(n\log{n})$ further interactions following $\tau$ is at most $n^{-3\eta}$ (for a suitable choice of constant).
  Taking a union bound, it follows that $b$ observes a difference between all pairs of rows within the next $O(n\log{n})$ rounds with probability $1-O(n^{-\eta})$.
  Now, whenever $b$ observes a difference between two residual rows, this means that it must have interacted with an agent $x$ such that in one of the executions associated with the rows, one of $d_x$ or $d_b$ is non-zero, so that an alarm would be raised.
  It follows that in the event that difference is observed between all pairs of rows from $R$, at most one of the possible residual rows fails to raise an alarm.

  Thus, upon sampling a further $\tau_2=O(n\log{n})$ oriented interactions following $\tau$ and without revealing the orientation of any marked interactions, we find that with probability $1-O(n^{-\eta})$ there exists at most one possible choice of residual row from $R$ that does not raise an alarm prior to round $\tau+\tau_2$.
  However, since the random bits are unrevealed and all choices thereof are equally likely, this safe row actually occurs with probability at most $2^{-k}=O(n^{-\eta})$.
  Summing over the failure probabilities, we obtain the result.  
\end{proof}

\begin{lemma}\label{lem:distinct}
  From any inconsistent configuration with distinct ranks,
  Algorithm~\ref{alg:det} raises an alarm within $O(n\log n)$
  interactions with high probability.
\end{lemma}

\begin{proof}
Since the ranks are distinct, we use \(a\) and \(a.\rank\) interchangeably throughout this proof.
Put 
\[
E=I_n-W^\top V \quad\text{and}\quad D=C-U^\top V.
\]
The $a$-th row of $D$ contains the residuals checked by agent $a$,
namely $D_{a,x}=c_x[a]-u_a^\top v_x$.
Since the configuration is inconsistent, either $E\ne0$ or $D\ne0$.

For the analysis, keep the ranks fixed and continue the vector updates
even after an alarm.
A write from $a$ to $b$ increases $c_b[a]$ by one and replaces $u_a$ by
$u_a+w_b$, while $V$ and $W$ remain unchanged. Thus only the $a$-th row
of $D=C-U^\top V$ changes, and its increment is
\[
  e_b^\top-w_b^\top V
  =e_b^\top(I_n-W^\top V)
  =E_{b,*},
\]
where $e_x$ is the standard unit column at coordinate $x$ and $E_{b,*}$
is the $b$-th row of $E$. Equivalently, the write updates
\[
D\gets D+e_a E_{b,*}.
\]
The subsequent mixing updates
\[
D \gets DP_{a,b}
\quad \text{and} \quad
E \gets P_{a,b}^{-1}\,E\,P_{a,b},
\]
where
\[
  P_{a,b}=I_n+2e_a e_b^\top+2e_b e_a^\top.
\]
Thus $P_{a,b}$ agrees with $I_n$ except that its $(a,b)$ and $(b,a)$ entries
are $2$; its submatrix on rows and columns $a,b$ is $H$.

If $E=0$ and $D\ne0$, then $E$ remains zero and every write leaves $D$
unchanged, so $D$ evolves by mixing alone. Choose a nonzero row of $D$
and apply Lemma~\ref{lem:observe} with the corresponding agent as $b$.
This gives an alarm within $O(n\log n)$ interactions w.h.p.

It remains to handle the more difficult case, $E\ne0$.
Observe that, at any time, $E$ is determined by its initial value and the sequence of
unordered interacting pairs from the start of the execution up to that
time. It does not depend on which agent initiates each interaction.
Since every mixing matrix $P_{a,b}$ is invertible,
$E$ remains nonzero, so it always has a nonzero row.
The difficulty is in making sure that this error propagates sufficiently quickly.

Our strategy here is similar to the proof of Lemma~\ref{lem:duplicate} in that we will embed a random bit string into the schedule which will propagate through residual rows in such a manner that all but at most one bit-string will trigger an alarm. However, we will not be able to reuse all of the technical machinery we developed above.
In particular, we cannot make use of a single residual row and will instead have to rely on several residual rows evolving in parallel.
The reason for this difficulty is that unlike
in the case of rank collision where we could rely on linear independence, here all contributions to the same row may be collinear.

As before, we shall warm up with the case of a single random bit.
First, consider an interaction between $a$ and $b$ with $E_{b,*}\ne0$ in two executions with schedules differing only in the orientation of this one interaction.
If $a$ is the initiator, the write adds $E_{b,*}$ to the $a$-th
row of $D$; if $a$ is the responder, it changes only the $b$-th row of $D$.
The difference between their $a$-th rows is therefore $E_{b,*}\ne0$ before mixing.
Furthermore, since the matrix $E$ on each round is identical in both executions, all subsequent writes add the same increments to the residual matrix $D$ in both executions.
Accordingly, the difference between the two residual rows $D_a$ across the two executions evolves by invertible mixing alone and thus remains non-zero.
 By Lemma~\ref{lem:observe},
agent $a$ observes a nonzero entry of this difference within
$O(n\log n)$ further interactions w.h.p. At the corresponding check,
at least one of the two executions has a nonzero residual and hence
raises an alarm.
Since the two orientations are equally likely, an alarm occurs with
constant probability within $O(n\log n)$ further interactions.

However, as before, we can sample more than just one random bit.
Fix any constant $\eta>0$ and set $k=\lceil \eta \log_2 n\rceil$. Then we can raise the success probability to at
least $1-O(n^{-\eta})$ by sampling $k$ random bits instead.
In order to sample these random bits, we shall mark $k$ interactions as follows. 
We maintain a set $M$ of agents that have participated in at least one marked interaction, where initially
$M=\emptyset$. 
Before \emph{every} interaction, we choose the smallest $b$ with $E_{b,*}\neq 0$ in the current matrix $E$.
We make this choice before sampling the next interacting pair and the chosen agent $b$ may change from one interaction to the next as $E$ evolves.
If the sampled pair consists of this $b$ and an agent $a\notin M$, we \emph{mark} the interaction and set
\[
  M\gets M\cup\{a,b\}.
\]
Otherwise, we leave $M$ unchanged and keep going until we have marked $k$ interactions.
Note that the chosen $b$ may already belong to $M$ and that only $b$'s partner $a$ is required to be outside $M$.

The requirement $a\notin M$ ensures that the orientations of earlier marked interactions do not affect the $a$-th row of $D$.
To see this,
compare two executions that differ only in the orientation of an earlier
marked interaction between $x$ and $y$.
The write creates a difference only in the $x$-th and $y$-th rows in $D$, and 
subsequent writes add the same increments to both matrices $D$.
At any interaction between $p$ and $q$, mixing right-multiplies both
matrices by $P_{p,q}$, which mixes entries within each row without mixing
different rows. Thus the difference remains confined to the $x$-th and $y$-th rows.
Since $a\notin\{x,y\}$, the $a$-th row of $D$ is unaffected by the orientation of that marked interaction.
Finally, observe that the choice to mark an interaction depends only on the un-oriented schedule and so the orientations of the marked interactions remain independent coin flips.

Not only does this marking procedure have the desired independence behavior,
but it is also sufficiently fast.
Before we obtain $k$ marks, we have $|M|\le2k$. The next interacting pair contains the currently chosen $b$ with probability $2/n$, and $b$'s interaction partner
is uniformly chosen among the remaining $n-1$ agents. Thus, for sufficiently
large $n$, the probability that the next interaction is marked is at least
$\frac{2}{n}\cdot (1-\frac{2k}{n-1})\ge\frac{1}{n}$.
By binomial domination and a Chernoff bound, $k$ marks are obtained within
$c_\eta \cdot n\log n$ interactions with probability at least
$1-O(n^{-\eta})$ for a sufficiently large constant $c_\eta$.

Our procedure is then as follows: We sample the first $\tau=O(n\log{n})$ interactions, perform our marking procedure and then reveal the orientation of all remaining unmarked interactions.
Since we cannot rely on linear independence, we need to obtain an injection from the set of possible orientations (and thus bit-strings) to the set of possible residual matrices at time $\tau$.
To this end, consider two schedules differing only in the orientation of marked interactions and consider the final marked interaction at which the two differ.
Let $b$ be the chosen agent in this marked interaction and $a$ be its partner.
Since $a$ participated in no earlier marked interaction, the two executions have the same $a$-th row of $D$ immediately before this interaction.
We define the mutual residual here to be the difference between the $a$th row of $D$ in the execution where $b$ initiates and the $a$th row of $D$ in the execution where $a$ initiates.
Before mixing, the mutual residual must be non-zero and since mixing is symmetric and invertible, it must remain so until at least the following interaction.
However, since the two schedules agree on all future interactions and so will change by the same increment, the mutual residual must remain non-zero in all future interactions.
Thus, since all unique bit-strings differ in at least one entry, every choice of bit-string produces a unique residual matrix at time $\tau$.
This gives us our first component.

The second component is again similar to that of Lemma~\ref{lem:duplicate}, except that we must compare whole residual matrices rather than individual residual rows.
As there, we may precisely determine the set $R$ of possible residual matrices at time $\tau$ based on the partially revealed schedule up until that round.
Furthermore, for each pair of distinct residual matrices $m_1,m_2 \in R$, we must have that their mutual residual $m_1-m_2$ has at least one non-zero row.
Assuming both associated schedules agree after time $\tau$, it follows that this row of the mutual residual must: (i) remain non-zero and (ii) evolve only via mixing.
We may therefore apply Lemma~\ref{lem:observe} (with the agent indexing its row as $b$ and a union bound over the at most $2^{2k}=O(n^{2\eta})$ pairs as in the proof of Lemma~\ref{lem:duplicate}) to find that with probability $1-O(n^{-\eta})$ a difference is observed between all pairs of residual matrices.
When a difference is observed between two candidate executions, the detector raises an alarm in at least one of them. Thus, if such a difference is observed for every pair of distinct residual matrices in $R$, at most one of the corresponding executions can avoid an alarm.

Therefore, if we sample a further $\tau_2=O(n\log{n})$ oriented interactions,
with probability $1-O(n^{-\eta})$,
all but at most one specific residual matrix from $R$ will trigger an alarm by time $\tau+\tau_2$.
Since the random bits are fair, independent and unrevealed, and uniquely determine the residual matrix, the probability of the scheduler actually obtaining this safe matrix is once again at most $2^{-k}=O(n^{-\eta})$.
Summing over the failure probabilities, we obtain the result.
\end{proof}

\begin{proof}[Proof of Lemma~\ref{lem:one}]
  Lemmas~\ref{lem:duplicate} and~\ref{lem:distinct} give the
  high probability bound.
Let $T$ be the number of interactions until the first alarm. By the high probability bound, for all sufficiently large $n$, there is an $L=O(n\log n)$ such that $\Pr(T>L)\le 1/2$ from every inconsistent configuration. Since inconsistency persists until an alarm (ranks do not change, and the proof of Lemma~\ref{lem:distinct} shows that $E\neq 0$, and $D\neq 0$ when $E=0$, persist), the same bound applies after each unsuccessful interval, giving $\Pr(T>jL)\le 2^{-j}$ for every integer $j\ge 0$. Hence
$\ex[T]\le L\sum_{j=0}^{\infty}2^{-j}=2L=O(n\log n)$.
For each of the finitely many smaller $n$, a direct check or a suitable write followed by a check gives a positive probability of an alarm within two interactions, which gives a finite expected time.
\end{proof}

\section{Obtaining the time--space tradeoff: smaller blocks}\label{sec:blocks}

To obtain the time--space tradeoff, we proceed like Austin et al.~\cite{ABF+25}:
For general $2\le\rho\le n$, we partition the rank range $[n]$ into $\lfloor n/\rho\rfloor$ \emph{blocks} of consecutive ranks as evenly as possible (so each block $B$ has $\rho \le |B| < 2\rho$).
Each agent $a$ runs the detector only within the block~$B$ containing its own rank:
When two agents whose ranks lie in the same block interact, they execute
\dualbasedetector{} (Algorithm~\ref{alg:det}) within that block. Cross-block
interactions leave the detector unchanged and raise no alarm.
To bound the time to the first alarm, it suffices to analyze the interactions within one block that can detect an error.

For $d = |B|$ being this block's width, $a$ stores vectors $u_a, v_a, w_a, c_a \in \Z^d$ (instead of in $\Z^n$),\footnote{In the initialization~\eqref{eq:init}, $e_{a.\rank}$ is thus a unit vector of length $d$.} indexed by the ranks in $B$ in increasing order.
This reduces the required number of states to $2^{O(\rho + \log n)}$ (where the $\log n$ is due to the rank).
For example, take $n=6$ and $\rho=3$. The block $B=\{4,5,6\}$ may
contain four agents with ranks $4,4,5,6$. Each of these four agents
stores vectors of length three, with rank $5$ in the second position.

We need the following notion of consistency for blocks, which coincides with Definition~\ref{def:config_consistency} when $B=[n]$:

\begin{definition}[Block consistency]
Let $B$ be a block of width $d$. If any rank in $B$ is missing or occurs more than once, then $B$ is \emph{inconsistent}. Otherwise, order the $d$ agents by increasing rank and use this order for the columns of the matrices $U,V,W,C\in\Z^{d\times d}$. In this case, $B$ is \emph{consistent} if both $W^\top V=I_d$ and $C=U^\top V$ hold, and \emph{inconsistent} otherwise.
\end{definition}
Note that there is at least one inconsistent block when two agents share the same rank.

\begin{corollary}\label{cor:blocks}
Fix an integer $\rho$ with $2\le\rho\le n$. If all blocks are initially consistent, they remain consistent and the detector never raises an alarm. Otherwise, the number of interactions until the first alarm is $O(\nsoverrho\log n)$ w.h.p.\ and $O(\nsoverrho\log\rho)$ in expectation.
\end{corollary}

\begin{proof}
Suppose first that all blocks are initially consistent. By Lemma~\ref{lem:safe}, every interaction within a block preserves its consistency and raises no alarm. Since the detector takes no action in cross-block interactions, all blocks remain consistent and no alarm is ever raised.

Now suppose that at least one block is inconsistent. Each consistent block contains exactly as many agents as its width.
Since the widths of all blocks sum to $n$, the total number of agents in the inconsistent blocks also equals the sum of their widths. Hence some inconsistent block $B$ contains $m\ge d$ agents, where $d=|B|\ge\rho$. Fix such a block.
  The subsequence of interactions within
  the block consists of independent uniform ordered pairs of its $m$ agents.

For the analysis, relabel the ranks in $B$ as $1,\ldots,d$ in
increasing order and index the vector coordinates accordingly.
If $m=d$, the resulting process is the single-block detector on $m$
agents. If $m>d$, append $m-d$ zeros to each of the four vectors
held by each agent. The added coordinates remain zero under writing
and mixing for all four vectors (in particular, no such coordinate for $c$-vector is changed
because no agent has the corresponding ``virtual'' rank).
Therefore, for the same sequence of interactions
within $B$, the padded execution with $m$-dimensional vectors agrees with the original
execution with $d$-dimensional vectors. Padding also preserves all
dot products, so every alarm check has the same outcome in both
executions.
Thus in both cases we may apply
Lemma~\ref{lem:one} with population size $m$ to count interactions
within the chosen block.

Each global interaction is internal to the chosen block $B$ with probability $p=\frac{m(m-1)}{n(n-1)}$. The waiting times for successive internal interactions are geometric with mean $1/p$ and are independent of the sequence of interacting pairs within $B$. Thus, by Lemma~\ref{lem:one}, the expected number of global interactions until the first alarm is at most
\[
  O\left(\frac{m\log m}{p}\right)
  = O\left(\frac{n(n-1)\log m}{m-1}\right)
  = O\left(\frac{n^2\log\rho}{\rho}\right),
\]
where the last step uses that $\log x/(x-1)$ is decreasing for $x>1$ and $m\geq\rho\geq 2$.

We next prove the high-probability bound. Fix any constant $\eta>0$. By Lemma~\ref{lem:one}, we can choose $\tau=\lceil c_\eta m\log m\rceil$ so that the probability that no alarm is raised in its next $\tau$ internal interactions is at most $m^{-\eta}$ (also for the finitely many $m$ below the threshold of Lemma~\ref{lem:one}, by repeating the two-interaction
argument from its proof).
Let $k=\lceil\log n/\log m\rceil$. Applying this bound successively to $k$ intervals, since
$B$ stays inconsistent until an alarm, we find that the probability that $B$ raises no alarm in its first $k\tau$ internal interactions is at most $m^{-\eta k}\le n^{-\eta}$.
Since $k\tau=O(m\log n)$ and each global interaction is internal to $B$ with probability $p=m(m-1)/(n(n-1))$, a Chernoff bound shows that the first $\lceil c\cdot\nsoverrho\log n\rceil$ global interactions include at least $k\tau$ internal interactions of $B$ with probability $1-O(n^{-\eta})$, for a sufficiently large constant $c$. A union bound over the two failure events gives the claimed high-probability bound.
\end{proof}

\section{Initialized rank assignment}\label{sec:rank-assignment}
We now construct the rank-assignment procedure used after a reset.
We first assume a single designated leader. Corollary~\ref{cor:rank-no-leader}
gives the same time and space bounds when the agents elect their own
leader.

\begin{lemma}[Initialized rank assignment]\label{lem:initialized-rank}
For every $n\ge2$ and integer $2\le\rho\le n$, there is a deterministic rank-assignment protocol using $2^{O(\rho+\log n)}$ states per agent such that, from the prescribed initialization with one leader and $n-1$ followers, all agents acquire distinct, fixed ranks in $[n]$ within $O(n \tau(\rho))$ interactions w.h.p., where $\tau(\rho)=\min\{\sqrt n,\noverrho\}\log n$.
\end{lemma}

\begin{proof}
  For $2\le\rho\le\sqrt n$, we use the deterministic implementation of
  Sudo's $\ranking$ protocol given in the revised full
  version~\cite[Section~7, Lemma~9]{Sud26arXiv}.
  One bit records whether an agent has been assigned a rank. Initially
  only the leader's bit is set. When an unassigned agent $x$ receives
  rank $j$, it writes $j$ to $x.\rank$ and sets its bit.
  From the prescribed initial configuration, the protocol assigns distinct, fixed
  ranks in $[n]$ within $O(n^{3/2}\log n)=O(n \tau(\rho))$ interactions
  w.h.p., using $O(\log n)$ bits per agent.

For $\sqrt n<\rho\le n$, the agents first obtain temporary names in
$[2n]$ and then convert them into distinct ranks in $[n]$. To coordinate
these two stages, we use the single-leader phase clock
of Angluin, Aspnes, and Eisenstat~\cite{AAE08} in the bounded form
described in~\cite[Lemma~7]{Sud26arXiv}. Each agent starts in phase~0.
Its local phase number never decreases and is capped at
$F=\lceil 2n/\rho\rceil+2$, the closing phase.
The agents' phases are loosely synchronized in the following sense.
For any fixed $c>0$, the phase clock protocol can be configured so that, w.h.p.,
both of the following hold for every phase $j$ from $1$ through $F$:
\begin{itemize}
  \item All agents are in phase $j$ together for at least $cn\log n$
        consecutive interactions.
  \item All agents reach phase $j$ within $O(jn\log n)$ interactions
        from the start.
\end{itemize}
The phase clock uses $O(F)=O(n/\rho)$ states per agent.

In phases~0 and~1, the agents run the labeling protocol of
G\k{a}sieniec et al.~\cite[Section~3]{GJLL25} with the prescribed leader
and $\varepsilon=1$. The protocol uses $O(n)$ states per agent and
assigns distinct temporary names in $[2n]$ to all agents within
$O(n\log n)$ interactions w.h.p. For sufficiently large $c$, the
common interval in phase~1 therefore ensures that, w.h.p., all agents
have received their names before the first agent enters phase~2
(see Appendix~\ref{app:rank}). Each agent freezes its name on leaving
the labeling stage (i.e., on entering phase~2).

For each agent $a$ with frozen name $\ell_a$, the goal is to set
  \begin{equation}\label{eq:compact-rank}
    a.\rank=1+\bigl|\{b:\ell_b<\ell_a\}\bigr|.
  \end{equation}
  A subset of a known finite set $S$ fits in a bitmap of $|S|$ bits,
  so all occupied names can be stored in $2n$ bits~\cite[Appendix~D]{ABF+25}.
  To use at most $\rho$ bits for the set, we partition $[2n]$ into
  $s=\lceil 2n/\rho\rceil$ consecutive intervals $I_1,\ldots,I_s$
  of width $\rho$ (the last may be shorter). The agents scan these
  intervals in order, one per phase. In phase $j+1$, every
  agent collects names in $I_j$ by set union, even if its own name lies
  outside $I_j$. On exit, agent $a$ adds the number of collected names
  below $\ell_a$ to its counter $p_a$ (Algorithm~\ref{alg:rank-compact}).
  Capping $p_a$ at $n-1$ ensures that the output $1+p_a$ lies in $[n]$
  even if the scan starts from an arbitrary state.

  \begin{algorithm}[!htb]
    \caption{Compressing names after the clock update in a ranking interaction $(a,b)$}\label{alg:rank-compact}
    \Variables{frozen name $\ell_x\in[2n]\cup\{\bot\}$, set $M_x$ of names from the current interval, counter $p_x\in[0,n-1]$, and output rank $x.\rank\in[n]$ for each agent $x\in\{a,b\}$}
    \Initially{$M_x=\varnothing$, $p_x=0$, and $x.\rank=1$ on a fresh assignment}
    \ForEach{agent $x\in\{a,b\}$ that enters a new phase $q\ge2$}{
      \If{$q>2$ and $\ell_x\ne\bot$}{
        $p_x\gets\min\{n-1,\ p_x+|\{y\in M_x:y<\ell_x\}|\}$\;
      }
      \eIf{$q=s+2$}{
        $x.\rank\gets1+p_x$\;
      }{
        $M_x\gets\{\ell_x\}\cap I_{q-1}$\;
      }
    }
    \If{$a$ and $b$ are now in the phase for the same $I_j$}{
      $(M_a,M_b)\gets(M_a\cup M_b,\ M_a\cup M_b)$\;
    }
  \end{algorithm}

  At the first time all agents are in phase~$j+1$, each occupied name
  $y\in I_j$ is in its holder's set. Start a two-way epidemic from that
  holder at this stopping time using the same subsequent pairs. Until the
  first exit, every agent reached by the epidemic has $y$ in its set.
  For any fixed $\eta>0$ and sufficiently large $c$, the epidemic takes
  more than $cn\log n$ interactions with probability at most $n^{-\eta-1}$ \cite{AAE08}.
  The clock provides this many common interactions per scan phase w.h.p.
  A union bound over the $2n$ possible names and the labeling and clock
  failures gives an overall failure probability of $O(n^{-\eta})$.

  Only occupied names enter the sets, so on success $p_a$ counts exactly
  the agents with names below $\ell_a$. By~\eqref{eq:compact-rank}, the
  ranks $a.\rank=1+p_a$ written in the closing phase form a permutation
  of $[n]$. All agents reach
  the closing phase $s+2$ within $O((s+2)n\log n)=O(n \tau(\rho))$
  interactions w.h.p. On every execution, each agent uses at most $\rho$
  bits for its set and $O(\log n)$ bits for its other registers.
\end{proof}

\begin{corollary}[Rank assignment without a designated leader]\label{cor:rank-no-leader}
The conclusion of Lemma~\ref{lem:initialized-rank} also holds when
all agents start in the same state.
\end{corollary}
\begin{proof}
  Fix a constant $\eta>0$.  
  Let $\calR$ be the algorithm described in Lemma~\ref{lem:initialized-rank}. 
  To achieve the goal, we combine $\calR$ with the leader election algorithm $\calL$ that we will describe as follows.
    
  In $\calL$, all agents start as followers.  
  Each agent counts its own interactions up to $2k$, where $k=\lceil c\log n\rceil$ (for $c > 0$ being a sufficiently large constant, see below).
  In its first $\ell=\lceil(\eta+2)\log_2 n\rceil$ interactions, it forms
  an identifier with $\ell$ bits by recording $0$ as initiator and $1$ as responder.
  Agents spread the largest completed identifier they have seen by epidemic.
  At its $k$th interaction, an agent becomes a leader if its identifier
  matches the largest it has seen. By binomial tails and the epidemic bound~\cite{AAE08},
  all agents complete their identifiers and learn the global maximum within $O(n \log n)$ interactions w.h.p. For sufficiently large $c$, a Chernoff bound and a union
  bound show that w.h.p.\ no agent reaches its $k$th interaction by then.
  The probability of any identifier collision is at most
  $\binom n2 2^{-\ell}\le n^{-\eta}/2$
  by~\cite[Lemma~17]{ARV25}. Hence w.h.p.\ exactly one agent becomes leader.

  Initially, all agents are \emph{unready} and their $\calR$ registers
  are in the prescribed follower state. An agent that remains a follower
  becomes \emph{ready} at the end of its $k$th interaction. A newly elected
  leader waits for another $k$ interactions. At the end of its $2k$th
  interaction, it loads the prescribed leader state of $\calR$ and becomes
  ready. 
  By a Chernoff bound, w.h.p., all followers become ready before the leader completes its $2k$th interaction:
  for sufficiently large $c$, after $\lceil 3nk/4\rceil$ interactions every agent has participated in at least $k$ and fewer than $2k$ interactions w.h.p. The leader thereafter becomes ready within a further $O(nk)=O(n\log n)$ interactions w.h.p.
  To conclude, by $\calL$, w.h.p., (i) the unique leader is elected, (ii) all agents become ready in $O(n \log n)$ interactions, and (iii) the leader becomes ready after all followers.

  Two agents take a step of $\calR$ exactly when both are ready at the
  start of their interaction. Consider any configuration reached just after
  the unique leader becomes ready, with all followers already ready.
  Every earlier $\calR$ step was between followers in the prescribed follower state. We use that, in $\calR$, such a step leaves both agents in that state. For $\sqrt n < \rho\leq n$, this holds because a follower's phase stays $0$ until a clock value raised by the leader reaches it, a follower receives a name only from a named agent, and Algorithm~\ref{alg:rank-compact} acts only from phase $2$ on.
  For $2\le\rho\le\sqrt n$, it holds for the same reasons in Sudo's $\ranking$ (cf.\ \cite[Algorithm~3 and proof of Corollary~3]{Sud26arXiv}).
  Hence these steps preserved their
  initial $\calR$ states, so the subsequent execution is exactly that
  of $\calR$ from its prescribed initialization. Since $\tau(\rho)\ge\log n$, the
  election and rank assignment together meet the time bound of
  Lemma~\ref{lem:initialized-rank}, with $O(\log n)$ extra bits per
  agent for the election.
\end{proof}

\section{The complete protocol}\label{sec:composition}
In this section, \dualbasedetector{} denotes the block detector of
Section~\ref{sec:blocks}, and \giveRanks{} denotes the rank-assignment
protocol of Section~\ref{sec:rank-assignment} that elects its own leader.
Our main routine (Algorithm~\ref{alg:wrapper}) follows the control flow of
Austin et al.~\cite[Protocol~1]{ABF+25}, using \giveRanks{} for rank
assignment and \dualbasedetector{} for verification.
We use the reset mechanism of Burman et al.~\cite{BCC+21} in the form
given by Austin et al.~\cite[Protocol~4]{ABF+25}. Whenever at least one
of the interacting agents is in \roleResetting, the pair calls
\propagatereset{} once.

\begin{algorithm}[!htb]
  \caption{The complete SS-RK protocol (initiator $a$, responder $b$)}\label{alg:wrapper}
  \uIf{$a.\role=\roleResetting$ or $b.\role=\roleResetting$}{
    Execute \propagatereset$(a,b)$ \tcp*{Algorithm~\ref{alg:propagate-reset}}
  }
  \ElseIf{$a.\role=b.\role=\roleRanking$}{
    Execute \giveRanks$(a,b)$ \tcp*{Corollary~\ref{cor:rank-no-leader}}
    $x.\countRK\gets\max\{0,x.\countRK-1\}$ for each $x\in\{a,b\}$\;
  }
  \ForEach{$(x,y)\in\{(a,b),(b,a)\}$}{
    \If{$x.\role=\roleRanking$ and ($x.\countRK=0$ or $y.\role=\roleVerifying$)}{
      Initialize $x$'s detector vectors by~\eqref{eq:init} for $x.\rank$ and set $x.\role\gets\roleVerifying$\;
    }
  }
  \If{$a.\role=b.\role=\roleVerifying$ and their ranks are in the same block}{
    Execute \dualbasedetector$(a,b)$ within that block \tcp*{Algorithm~\ref{alg:det}}
    \lIf{an alarm is raised}{$(a.\role,a.\countRS,a.\delayTimer)\gets(\roleResetting,r_{\max},d_{\max})$}
  }
\end{algorithm}

At any given time, each agent has one of three roles:
\roleResetting, \roleRanking, or \roleVerifying.
The roles are switched from \roleResetting{} to \roleRanking{} to \roleVerifying{} as the protocol progresses, 
and an agent returns to \roleResetting{} only when it raises an alarm or is recruited by a resetting agent whose reset counter is positive. 
When two agents in \roleVerifying{} interact, they execute \dualbasedetector{}
if their ranks are in the same block.
When an alarm is raised, the initiator starts a reset signal, which spreads through the population.
Using two counters, $\propagatereset$ ensures that
once an alarm is raised,
the population reaches a configuration in which all agents are in
\roleResetting{} within $O(n\log n)$ interactions w.h.p.
As each agent enters \roleRanking, it initializes its variables for \giveRanks{}.
The countdown timer for $\giveRanks$ gives the agents time to complete rank assignment
before any agent resumes verification. Each agent initializes its detector
vectors for its current rank when it enters \roleVerifying.
If all ranks are distinct and fixed before the first agent resumes
verification, no further alarm is raised. If any block is still inconsistent
when all agents have entered \roleVerifying, \dualbasedetector{} raises
another alarm within the next $O(\nsoverrho\log n)$ interactions w.h.p.,
and the process repeats.

\begin{algorithm}[!htb]
  \caption{\propagatereset$(a,b)$ for initiator $a$ and responder $b$}\label{alg:propagate-reset}
  \If{exactly one agent is in \roleResetting{} and its reset counter is positive}{
    Let $y$ be the other agent\;
    $(y.\role,y.\countRS,y.\delayTimer)\gets(\roleResetting,0,d_{\max})$\;
  }
  \lIf{$a.\role=b.\role=\roleResetting$}{$a.\countRS\gets b.\countRS\gets\max\{a.\countRS-1,b.\countRS-1,0\}$}
  \ForEach{$(x,y)\in\{(a,b),(b,a)\}$ with $x.\role=\roleResetting$ and $x.\countRS=0$}{
    \lIf{$x.\countRS$ just became zero (it was positive at the start of the interaction)}{$x.\delayTimer\gets d_{\max}$}
    \lElse{$x.\delayTimer\gets\max\{0,x.\delayTimer-1\}$}
    \If{$x.\delayTimer=0$ or $y.\role\ne\roleResetting$}{
      Initialize $x$'s election, clock, and assignment registers as in Corollary~\ref{cor:rank-no-leader}\;
      $(x.\rank,x.\countRK,x.\role)\gets(1,b_{\max},\roleRanking)$\;
    }
  }
\end{algorithm}

Call a configuration \emph{safe} if all agents are in \roleVerifying{} and
every block is consistent. Their ranks then form a permutation of $[n]$,
and Corollary~\ref{cor:blocks} gives closure under every interaction.
Write $\tau=\tau(\rho)$ as in Lemma~\ref{lem:initialized-rank}.

\begin{lemma}\label{lem:controller}
Both of the following bounds hold w.h.p.
\textup{(i)} From any configuration, within $O(n\tau)$ interactions either
an alarm is raised or all agents are in \roleVerifying.
\textup{(ii)} After an alarm, the population reaches a safe configuration
within $O(n\tau)$ interactions.
\end{lemma}
\begin{proof}
Fix $\eta>0$. We choose the constants in $r_{\max},d_{\max}=\Theta(\log n)$
and $b_{\max}=\Theta(\tau)$ so that each failure probability below is
$O(n^{-\eta})$.

For \textup{(i)}, consider the execution up to the first alarm.
Alistarh et al.~\cite[Lemma~1]{ADK+17} proved that if every interacting
pair with counters $r,s$ sets both to $\max\{r-1,s-1,0\}$, then all counters
reach zero within $O(n(m+\log n))$ interactions w.h.p., where $m$ is the
largest initial counter value. Treating the counter of each nonresetting
agent as zero, our reset counters follow this rule up to the first alarm.
Since $m\le r_{\max}=O(\log n)$,
all reset counters reach zero within $O(n\log n)$ interactions w.h.p.\
unless an alarm is raised earlier.
Each remaining resetting agent enters \roleRanking{} within its next $d_{\max}$
interactions. Once no agent remains in \roleResetting, each ranking agent starts verifying within
its next $b_{\max}$ interactions. Chernoff bounds and a union bound over
the agents show that all agents start verifying within another $O(n\tau)$
interactions w.h.p.\ unless an alarm is raised earlier, proving \textup{(i)}
since $\tau\ge\log n$.

For \textup{(ii)}, an alarm sets the initiator's reset counter to $r_{\max}$.
Each interaction between agents with counters $r,s$ leaves both counters
at least $\max\{r-1,s-1,0\}$. Thus the reset counter is a propagating variable in the sense of
Sudo et al.~\cite[Lemma~5]{SOK+20}. By their lemma, for suitable constants
$c_1,c_2>0$, after $\lceil c_1 n\log n\rceil$ interactions every counter
is at least $r_{\max}-c_2\log n$ w.h.p. Taking $r_{\max}>c_2\log n$
ensures that all agents are then in \roleResetting{} with positive counters.

Once all agents are in \roleResetting{} with positive reset counters, consider the next $\lceil c_3 n\log n\rceil$ interactions, where $c_3>0$ is a sufficiently large constant. By~\cite[Lemma~1]{ADK+17}, this interval suffices w.h.p.\ for all counters to reach zero under the
reset-counter update rule. To see that the rule applies throughout the interval, consider the first agent to leave \roleResetting. Its partner is still in \roleResetting, so the agent can leave only after its counter reaches zero and it participates in $d_{\max}$
further interactions. By a Chernoff bound and a union bound over the agents, we can choose $d_{\max}$ large enough that w.h.p.\ no agent participates $d_{\max}$ times in the interval. All agents then enter \roleRanking{} within another $O(n\log n)$
interactions w.h.p., as in \textup{(i)}.

Allow $c_4 n\tau$ interactions for rank assignment from the first entry
into \roleRanking, for a sufficiently large constant $c_4$.
No agent can enter \roleVerifying{} until some agent's ranking countdown
reaches zero. Since $\tau\ge\log n$,
we can choose $b_{\max}=\Theta(\tau)$ large enough that w.h.p.\ no countdown reaches zero during this interval, by a Chernoff bound.
To apply the election argument of Corollary~\ref{cor:rank-no-leader},
observe that each agent participates in only $O(\log n)$ interactions
between the first and last entries into \roleRanking{} w.h.p., and that
eligibility for an election step depends only on the pair's roles before
the interaction. Its orientation therefore supplies a fair bit. With a
sufficiently large coefficient in $k=\Theta(\log n)$, the corollary's
bounds still ensure that all agents learn the maximum identifier before
any agent decides, at its $k$th eligible interaction, whether to become
a leader. They also ensure that all followers are ready before the unique
leader becomes ready. Including
the early-exit probability in the union bound, all ranks are distinct and
fixed by the deadline w.h.p.

On this event, all ranks are fixed before verification begins. Each agent
initializes its detector vectors when it enters \roleVerifying. Since the
detector uses those vectors only from that point on, it behaves as if all
agents had initialized their vectors as soon as the ranks became fixed.
The distinct ranks make every block consistent under this initialization,
so Corollary~\ref{cor:blocks} ensures that the blocks remain consistent
and no further alarm is raised. By part~\textup{(i)}, all agents are then
in \roleVerifying{} within another $O(n\tau)$ interactions w.h.p., at
which point the configuration is safe.
\end{proof}

\begin{proof}[Proof of Theorem~\ref{thm:main}]
By Lemma~\ref{lem:controller}(i), within $O(n\tau)$ interactions w.h.p.,
either an alarm is raised or all agents are verifying. In the latter case,
the configuration is already safe if all blocks are consistent. Otherwise,
Corollary~\ref{cor:blocks} bounds the wait for an alarm by
$O(\nsoverrho\log\rho)$ interactions in expectation and
$O(\nsoverrho\log n)$ interactions w.h.p. After an alarm,
Lemma~\ref{lem:controller}(ii) gives safety within another $O(n\tau)$
interactions w.h.p.

To compare these bounds, let $m=\max\{\sqrt n,\rho\}$. Since
$\log n\leq 2 \log m$, $m-1<m$, and $\log x/(x-1)$ decreases for $x>1$, we have
\[
  n\tau=\frac{n^2}{m}\log n
  \le \frac{2n^2\log m}{m-1}
  \le \frac{2n^2\log \rho}{\rho-1}
  =O\left(\nsoverrho\log\rho\right).
\]
Since $\rho\le n$, a union bound over the failure events in
Lemma~\ref{lem:controller}(i), Corollary~\ref{cor:blocks}, and
Lemma~\ref{lem:controller}(ii) gives safety within
$O(\nsoverrho\log n)$ interactions w.h.p.

For the expected bound, Markov's inequality gives probability at least $3/4$
of detecting an inconsistent block within $O(\nsoverrho\log\rho)$ interactions
once all agents are verifying. Together with Lemma~\ref{lem:controller}, this
gives probability at least $1/2$ of reaching safety within
$O(\nsoverrho\log\rho)$ interactions from any configuration for sufficiently
large $n$. Applying this bound in successive intervals gives the same bound
in expectation by summing the geometric tail.
For the finitely many smaller $n$, use the $n$-state ranking
protocol of~\cite{CIW12,BCC+21}, whose finite worst-case mean gives a
geometric tail by the same argument. Each agent uses $O(\log n)$ additional bits
to manage its role, preserving
the $O(\rho+\log n)$ bound.
\end{proof}

\section*{AI usage disclosure}

These results were obtained with the assistance of AI, however we take full responsibility for all work presented here.
Specifically, without the assistance of a model, we obtained a weaker version of this result which achieved $O(\frac{n}{\rho}\log{\rho})$ parallel time in expectation and $O(\frac{n}{\rho}\log{n})$ w.h.p.\ while using $O(\rho\log{\rho}+\log{n})$ bits.
This essentially extended the result of Sudo \cite{Sud26} to the entire regime covered by Austin et al. \cite{ABF+25} via a combination of the two methods.
However, in the process of discussing this preliminary result with GPT-6.2 Astra, we were able to obtain a stronger detector and precursor to the detection mechanism we present in this document.
This conversation also provided an initial variant of the correctness argument given here, although it has been thoroughly refactored since.

\bibliographystyle{alpha}
\bibliography{population}
\clearpage
\appendix
\section{Assigning temporary names}\label{app:rank}
For $\sqrt n<\rho\le n$, Section~\ref{sec:rank-assignment} uses the
labeling protocol of G\k{a}sieniec, Jansson, Levcopoulos, and
Lingas~\cite[Section~3]{GJLL25} with $\varepsilon=1$. After the clock
update, the interacting agents execute a labeling step whenever each
is in phase~0 or~1, even if their phases differ. Each agent freezes
its name when it leaves the labeling stage.

The leader starts with name
$1$ and the interval $[2,n]$. Followers have a blank name and an empty
interval. A named agent can split its interval when it gives a name to
an unnamed agent. The leader counts its own interactions and broadcasts
a message enabling a second rule. An agent with name $i\in[n]$ that has
exhausted its interval and received the message may use this rule once
to assign the name $n+i$ to an unnamed agent.

Until the first agent leaves the labeling stage, the labeling registers
agree with those of a standalone run on the same sequence of ordered
pairs. By Theorem~1 of~\cite{GJLL25}, such a run assigns distinct
names in $[2n]$ within $O(n\log n)$ interactions w.h.p. For sufficiently
large $c$, the common interval in phase~1 provides this many interactions
before the first exit w.h.p. The labeling registers use $O(\log n)$
bits per agent.
\end{document}